\documentclass[aps,prl,reprint,superscriptaddress,amsmath,amssymb,longbibliography]{revtex4-2}
\usepackage{hyperref}

\newcommand{\Q}{\mathcal{Q}}
\newcommand{\Co}{\mathcal{C}}
\newcommand{\Dc}{\mathcal{D}}
\newcommand{\M}{\mathcal{M}}
\newcommand{\La}{\mathcal{L}}

\begin{document}

\title{Tilting Initial Hypersurfaces and Counting Degrees of Freedom in Field Theory}
\affiliation{Hubei University of Education, Wuhan 430205, China}
\affiliation{School of Physics, Huazhong University of Science and Technology, Wuhan 430074, China}
\affiliation{Key Laboratory of Quark and Lepton Physics (MOE), Central China Normal University, Wuhan 430079, China}

\author{Kun Hu}
\affiliation{Hubei University of Education, Wuhan 430205, China}
\affiliation{Key Laboratory of Quark and Lepton Physics (MOE), Central China Normal University, Wuhan 430079, China}

\author{Yipeng Liu}
\email{yipengliu@hust.edu.cn}
\affiliation{School of Physics, Huazhong University of Science and Technology, Wuhan 430074, China}

\author{Taotao Qiu}
\affiliation{School of Physics, Huazhong University of Science and Technology, Wuhan 430074, China}

\author{Zhongkun Hu}
\affiliation{School of Physics, Huazhong University of Science and Technology, Wuhan 430074, China}

\begin{abstract}
On regular branches of first-order field theories, primary multiplier gradients cancel if and only if every velocity Hessian null vector extends to first order under hypersurface tilts. At the secondary stage, local lapse factorization and the Jacobi identity force the multiplier response to act pointwise. We find eight local degrees of freedom on a regular branch of covariant $f(\Q)$ gravity. Near homogeneity, the normalized final bracket controls the linear recovery of a longitudinal kinetic term at fixed nonzero wave number on axisymmetric backgrounds.
\end{abstract}
\maketitle

\textit{Introduction.}---The local number of physical degrees of freedom in a constrained field theory depends on how the constraints restrict evolution off an initial hypersurface. Whenever the canonical momenta leave velocity components undetermined, the Dirac--Bergmann algorithm assigns Lagrange multipliers to them and enforces preservation of the constraints in time \cite{Dirac1964,Henneaux1992}. In field theory, however, spatial derivatives of these multipliers can couple neighboring points, so pointwise matrix ranks no longer decide whether the consistency equations can be solved.

Apparent multiplier gradients have complicated the primary constraint analysis of nonlinear $f(\Q)$ gravity \cite{fq171003116,fq220412826,fq230802250} and the parity-violating extension of the symmetric teleparallel equivalent of general relativity (STEGR) \cite{GanzSpinelli2026}, and an analogous difficulty arises when preserving a secondary constraint in $f(T)$ gravity \cite{LiMiaoMiao2011,BlagojevicNester2020,FerraroGuzman2018}; in nonprojectable Ho\v{r}ava gravity, an elliptic equation for the lapse multiplier genuinely survives \cite{DonnellyJacobson2011}. These cases call for general criteria deciding when the consistency equations reduce to algebraic conditions at each point.

We obtain such criteria from two independent variations of the initial hypersurface. First, an infinitesimal tilt mixes temporal and spatial derivatives: on regular branches of first-order theories, primary multiplier gradients cancel if and only if every undetermined velocity direction adjusts to the tilt while remaining invisible to the momenta to first order. Second, varying the local proper-time advance along the normal tests the secondary stage: when an arbitrary lapse factors out of the secondary conditions and the remaining multiplier response is lapse independent, the Jacobi identity forces that response to act pointwise.

The constraint structure can itself degenerate as a background approaches homogeneity, causing an additional polarization present on a regular branch to lose its quadratic kinetic term in the homogeneous limit. Because counting degrees of freedom alone does not determine how rapidly that kinetic term recovers away from homogeneity, we extract its scaling directly from the constraint algebra of $f(\Q)$ gravity.

On explicit regular branches, we obtain eight local degrees of freedom in covariant $f(\Q)$ gravity (matching an independent coincident-gauge calculation), five in Weitzenb\"ock $f(T)$ gravity, and eight in parity-violating STEGR. At fixed nonzero physical wave number along an axisymmetric family approaching homogeneity, the normalized final constraint bracket fixes the kinetic coefficient of a longitudinal polarization, which recovers linearly with the radial gradient of $f'(\Q)$.

\textit{Tilting the initial hypersurface.}---Consider a first-order density $\La(q^I,\dot q^I,\partial_i q^I)$ with momenta $\pi_I=\partial\La/\partial\dot q^I$ and symmetric velocity Hessian $W_{IJ}=\partial\pi_I/\partial\dot q^J$. Assume locally constant rank in field and first-derivative space so that solving an invertible block for $\dot q^a$ yields independent primary constraints $\Co_A=\pi_A-\theta_A(q,\partial_i q,\pi_a)\approx0$. Under $H_T=H_c+\int d^3x\,\lambda^A\Co_A$, Hamilton's equations give $\dot q^I=\{q^I,H_c\}+Z_A^I\lambda^A$, where the null vectors of $W$ satisfy $Z_A^I W_{IJ}=0$ and $Z_A^B=\delta_A{}^B$.

Hold fields and first derivatives fixed at one event and vary the normal covector $k$ in the second-order principal symbol,
\begin{equation}
 W_{IJ}(k)=
 \frac{\partial^2\La}
 {\partial(\partial_\mu q^I)\,\partial(\partial_\nu q^J)}
 k_\mu k_\nu,\qquad
 Z_A^I=\frac{\partial\Co_A}{\partial\pi_I} .
 \label{eq:symbol}
\end{equation}
For $k=dt+\epsilon s_i dx^i$, tilting $t'=t+\epsilon s_i x^i$ replaces $\partial_i$ by $\partial_{i'}+\epsilon s_i\partial_{t'}$, giving $W(k)=W+\epsilon\,\delta W+O(\epsilon^2)$ with $W=W(dt)$, $\delta W=s_i M^i$, and
$M^i_{IJ}=\frac{\partial^2\La}{\partial\dot q^I\,\partial(\partial_i q^J)}
+\frac{\partial^2\La}{\partial\dot q^J\,\partial(\partial_i q^I)}$.
Requiring each undetermined velocity direction to extend as $Z_A+\epsilon\,\delta Z_A$ with $W(k)(Z_A+\epsilon\,\delta Z_A)=O(\epsilon^2)$ yields
\begin{equation}
 \bigl(\exists\,\delta Z_A:\ W\delta Z_A=-\delta W Z_A\bigr)
 \ \Longleftrightarrow\
 Z_B^T\delta W Z_A=0\ (\forall B) ,
 \label{eq:continuation}
\end{equation}
since symmetry of $W$ identifies $\operatorname{Ran}W$ with $(\ker W)^\perp$.

In phase space, differentiating the primary identities with respect to $\partial_i q^J$ at fixed velocities gives
$P_{AJ}{}^i\equiv\frac{\partial\theta_A}{\partial(\partial_i q^J)}=Z_A^I\frac{\partial^2\La}{\partial\dot q^I\,\partial(\partial_i q^J)}$.
Let $G=\int d^3x\,\lambda^B\Co_B$ and $\delta_\lambda=\{\cdot,G\}$. The canonical variations $\delta_\lambda q^I=Z_B^I\lambda^B$ and $\delta_\lambda\pi_I=(\partial\theta_B/\partial q^I)\lambda^B-\partial_i(P_{BI}{}^i\lambda^B)$ yield, for compactly supported or periodic test functions,
\begin{equation}
 \left.\dot{\Co}_A\right|_{\partial\lambda}
 =-(Z_A^I P_{BI}{}^i+P_{AI}{}^i Z_B^I)\partial_i\lambda^B
 =-Z_A^T M^i Z_B\,\partial_i\lambda^B .
 \label{eq:projection}
\end{equation}
Since $s_i$ and interior gradients $\partial_i\lambda^B$ are arbitrary, Eqs.~\eqref{eq:continuation} and \eqref{eq:projection} prove that primary multiplier gradients cancel identically if and only if every null vector of $W$ extends to first order under arbitrary infinitesimal tilts. A surviving gradient thus signals that a tilt lets the momenta distinguish a previously undetermined velocity combination at first order.

For a given tilt, set $p=\operatorname{rank}[Z_A^T\delta W Z_B]_{AB}$. In a basis ending with the null vectors, the Schur complement of the invertible velocity block is $\epsilon[Z_A^T\delta W Z_B]_{AB}+O(\epsilon^2)$, so for sufficiently small $\epsilon\ne0$ (Sec.~S1),
\begin{equation}
 \operatorname{rank}W(n+\epsilon s)\geq\operatorname{rank}W(n)+p,
 \qquad n=dt .
 \label{eq:rank-bound}
\end{equation}
Although $p=0$ removes the linear jump, the rank can still rise at second order.

Suppose the symbol obeys joint Lorentz covariance $R_\Lambda^T W(\Lambda k;\Lambda b)R_\Lambda=W(k;b)$ on fields, first derivatives, and any external data $b$. Choose a boost $\Lambda$ such that $n'=\Lambda n$ is the normalized tilted timelike covector (rescaling $k$ multiplies $W(k)$ by a nonzero scalar and leaves its rank unchanged). If small inverse boosts $\Lambda^{-1}b$ stay in a constant-rank neighborhood of $W(n;\cdot)$ ($n=dt$), replacing $b$ by $\Lambda^{-1}b$ gives
\begin{equation}
 \begin{aligned}
 W(n';b)&=R_\Lambda^{-T}W(n;\Lambda^{-1}b)R_\Lambda^{-1},\\
 Z_A(n';b)&=R_\Lambda Z_A(n;\Lambda^{-1}b).
 \end{aligned}
 \label{eq:inverse-boost}
\end{equation}
Every small tilt then preserves the exact rank and removes primary multiplier gradients without requiring internal gauge symmetry (Maxwell and Proca theories share the same symbol).\footnote{See Supplemental Material for derivations and examples, including the characteristic analysis \cite{Abalos2019}, quadratic gravity \cite{Blixt2019,DAmbrosio2021,Ferrara2026}, and symplectic reduction \cite{FaddeevJackiw1988}.}\nocite{Abalos2019,Blixt2019,DAmbrosio2021,Ferrara2026,FaddeevJackiw1988} When external time-direction data transform as well, regularity at fixed external data no longer controls $\Lambda^{-1}b$. Causality and well-posedness do not by themselves imply the tilt criterion: adding $\tfrac12(A-\dot q)^2$ to the Floreanini--Jackiw chiral boson $\tfrac12\dot q\,q'-\tfrac12(q')^2$ \cite{Floreanini1987,Devecchi1994} leaves the physical transport equation $\dot j=j'$ ($j=q'$) intact while moving $\partial_x\lambda$ from the primary to the tertiary step (Sec.~S2).

\textit{Covariance and boundary currents.}---Covariant $f(\Q)$ gravity introduces second spatial derivatives of the connection coordinates $\xi^a$ into the momenta. Consider a density admitting the split $\La_1=p_a\dot\xi^a+L-V$, where $L(q,\dot q,\partial_i q;\xi,\partial_i\xi,\dots,\partial_{i_1}\cdots\partial_{i_m}\xi)$ is independent of $p_a$ and $V$ contains no velocities. Eliminating the trivial second-class pair $(\pi_{\xi^a}-p_a,\pi_{p_a})$ leaves canonical pairs $(q^I,\pi_I;\xi^a,p_a)$ with all remaining primaries $\Co_A$ independent of $p_a$. Because $\delta\Co_A/\delta p_a=0$, every variation with respect to $\xi^a$ and its spatial gradients drops out of the primary Poisson bracket:
\begin{equation}
 \{\Co[u],\Co[v]\}_{q,\pi;\xi,p}
 =\{\Co[u],\Co[v]\}_{q,\pi\,|\,\xi}.
 \label{eq:restricted-bracket}
\end{equation}
Because Eq.~\eqref{eq:restricted-bracket} holds for primary brackets without freezing $\xi^a$, the tilt test~\eqref{eq:projection} carries over to the restricted symbol $W^{(q)}_{IJ}(k)$ computed from $L$ at fixed spatial $\xi^a$, while moving velocity-independent first spatial derivatives between $L$ and $V$ modifies only $O(\epsilon^2)$ terms.

A Lorentz boost still applies indirectly through a covariant reference symbol $W_*$ obeying Eq.~\eqref{eq:inverse-boost}. If, in the same field variables, $W^{(q)}$ differs from $W_*$ only by purely spatial terms,
\begin{equation}
 W^{(q)}(k)=W_*(k)+S^{ij}k_i k_j ,
 \label{eq:tilt-transfer}
\end{equation}
evaluating $W^{(q)}(n+\epsilon s)$ on the exact null vectors $Z_*(n+\epsilon s)$ of $W_*$ leaves $\epsilon^2 S^{ij}s_i s_j Z_*(n+\epsilon s)=O(\epsilon^2)$. All null vectors of $W^{(q)}(n)=W_*(n)$ therefore extend to first order without transforming the fixed spatial data in $S^{ij}$.

To construct $W_*$ for the covariant variables $q^I=(h_{ij},N,N^i,v^a,\varphi)$, introduce the metric nonmetricity scalar $\Q_0$ built with $\partial_\alpha g_{\mu\nu}$ in place of $Q_{\alpha\mu\nu}$ and let $J$ be the Jacobian of $(h_{ij},N,N^i)\mapsto g_{\mu\nu}$. Under constant linear coordinate changes, the symbol of $\sqrt{-g}\,\varphi\Q_0$ satisfies Eq.~\eqref{eq:inverse-boost}. In an adapted orthonormal frame, the invertible block of $W_{\Q_0}(dt)$ is trace-reversal on the six spatial metric amplitudes, $H^T W_{\Q_0}(dt)H=\tfrac12[H_{ij}H^{ij}-(H_i{}^i)^2]$ (Sec.~S3), giving rank six for all timelike $k$ when $\varphi\ne0$. Pulling $W_{\Q_0}(k)$ back to $(h_{ij},N,N^i)$ and adjoining five null directions for $(v^a,\varphi)$ defines
\begin{equation}
 W_*(k)=\sqrt{-g}\,\varphi\,\operatorname{diag}\bigl(J^T W_{\Q_0}(k)J,\,0_{5\times5}\bigr),
 \label{eq:ref-symbol}
\end{equation}
which accounts for all nine null directions among the fifteen variables $q^I$. For any flat, torsion-free connection with $E_\mu^a=\partial_\mu\xi^a$, subtracting $\Q_0=\mathcal R+\Dc_\mu B_0^\mu$ from $\Q=\mathcal R+\Dc_\mu B^\mu$ \cite{GeometricalTrinity2019} gives, using $\partial_\alpha E_\beta^a=\partial_\beta E_\alpha^a$ in the traces,
\begin{equation}
 B^\mu-B_0^\mu=
 \left[(E^{-1})^\mu{}_a g^{\nu\beta}
 -(E^{-1})^\nu{}_a g^{\mu\beta}\right]\partial_\nu E_\beta^a .
 \label{eq:connection-antisymmetry}
\end{equation}
The coefficient in brackets in Eq.~\eqref{eq:connection-antisymmetry} is antisymmetric in $\mu,\nu$, so its contraction with $k_\mu k_\nu$ vanishes for every covector $k$. Because the $(00\beta)$ coefficient also vanishes, every $\partial_0 E_i^a$ multiplies only spatial scalar gradients $\partial_j\varphi$ after integrating $\varphi\,\Dc_\mu(B^\mu-B_0^\mu)$ by parts. Substituting $\partial_i E_0^a$ for $\partial_0 E_i^a$ with $E_0^a=Nv^a+N^i E_i^a$ therefore adds only purely spatial terms. Since the ADM boundary divergence dropped from $\sqrt{-g}\,\varphi\Q_0$ likewise has antisymmetric velocity--gradient pairing and leaves the symbol unchanged up to purely spatial terms (Sec.~S3), the restricted symbol satisfies Eq.~\eqref{eq:tilt-transfer} without restricting the dynamical connection. The current can therefore change the momenta and their constraint algebra while preserving the first-order response to a tilt.

Eliminating $\varphi$ in favor of the original nonlinear density $\sqrt{-g}\,f(X)$ ($X=T,\Q$) yields $W_f(k)=\sqrt{-g}\,[f'W_X(k)+f''v(k)v(k)^T]$ with $v_I(k)=k_\mu\partial X/\partial(\partial_\mu q^I)$, distinct from both the restricted symbol~\eqref{eq:tilt-transfer} and the reference symbol~\eqref{eq:ref-symbol}. On spatially flat Friedmann--Lema\^{i}tre--Robertson--Walker (FLRW) data with $X=-6H^2$, choosing the diagonal tetrad or the coincident metric with $a=1$ at the event and assuming $Hf'f''\ne0$ and $f'+2Xf''\ne0$, tilting to $k=dt+\epsilon\,dx^1$ raises $\operatorname{rank}W_f(k)$ from $6$ ($\epsilon=0$) to $7$ ($0<|\epsilon|<1$) even though $v(dt)^T Z_A=0$ preserves first-order continuation (Sec.~S1). By Eq.~\eqref{eq:inverse-boost}, homogeneous data therefore lie outside any regular rank-6 neighborhood. Throughout the remainder of the Letter, $\epsilon$ denotes tilts and $\delta$ denotes background inhomogeneity.

\textit{Local normal evolution.}---Primary cancellation still permits secondary spatial operators, as in $\La=\tfrac12\dot q^2-\tfrac12(\nabla A)^2$ where $\pi_A\approx0$ yields $\nabla^2 A\approx0$ and $\nabla^2\lambda_A\approx0$ (analogous to nonprojectable Ho\v{r}ava gravity \cite{DonnellyJacobson2011}). Suppose the primary matrix $\M$ acts pointwise with locally constant rank on $\Sigma_1$ and null basis $z_a^A$. For compactly supported $u^a,w^a$, set $P[u]=\int d^3x\,u^a z_a^A\Co_A$ and $S[w]=\{P[w],H_c\}$. On the locus $\Sigma_2\subset\Sigma_1$ where $S=0$, define the mixed operator
\begin{equation}
 \{S[w],P[u]\}\approx_2\int d^3x\,w^a(\mathcal K_N u)_a .
 \label{eq:secondary-operator}
\end{equation}
Pick a local primary solution $\lambda_{\rm part}^A$ and set $H_{\rm part}=H_c+\int d^3x\,\lambda_{\rm part}^A\Co_A$. The flow of $P[u]$ is tangent to $\Sigma_1$, and $H_{\rm part}$ is tangent to $\Sigma_1$ at $\Sigma_2$. Differentiating $\{P[w],P[u]\}\approx_1 0$ along $H_{\rm part}$ and $\{P[w],H_{\rm part}\}\approx_1 S[w]$ along $P[u]$ on $\Sigma_2$, we obtain from the Jacobi identity
\begin{equation}
 \begin{aligned}
 \{S[w],P[u]\}-\{S[u],P[w]\}
 \approx_2{}&\{\{P[w],P[u]\},H_{\rm part}\}\\
 \approx_2{}&0 ,
 \end{aligned}
 \label{eq:secondary-jacobi}
\end{equation}
so $\mathcal K_N$ is formally self-adjoint on $\Sigma_2$ (unchanged under Dirac elimination of invertible primaries). For first-order $\mathcal K_N=A^i\partial_i+B$, integration by parts gives $A^i=-(A^i)^T$ and $B-B^T=\partial_i A^i$; hence first-order spatial derivatives vanish identically when a single real multiplier remains.

\textit{Local lapse factorization.}---The following sufficient condition applies to any differential order and any number of remaining multipliers. Suppose $P$ leaves $N$ fixed and $\{P[w],H_c[N]\}\approx_1\int d^3x\,N w^a S_a$ with $\{S_a,P[u]\}\approx_2(\mathcal K u)_a$, where $P$, $S_a$, and $\mathcal K$ are independent of $N$. Suppose further that at each point of $\Sigma_2$ on this branch, arbitrary local variations of $N$ at fixed remaining canonical data preserve all primary constraints and keep the primary consistency equations solvable. Because $S_a$ is unchanged, the data stay on $\Sigma_2$, and for every such lapse the operator in Eq.~\eqref{eq:secondary-operator} factors as $\mathcal K_N=N\mathcal K$. Equation~\eqref{eq:secondary-jacobi} then yields
\begin{equation}
 \int d^3x\,N\big[w^a(\mathcal K u)_a-u^a(\mathcal K w)_a\big]=0 .
 \label{eq:lapse-weight}
\end{equation}
Locally varying $N\to N+\alpha f$ forces $w^a(\mathcal K u)_a=u^a(\mathcal K w)_a$ pointwise. If $u(x)=0$, arbitrary $w(x)$ gives $(\mathcal K u)(x)=0$, so $\mathcal K$ acts algebraically:
\begin{equation}
 (\mathcal K u)_a(x)=k_{ab}(x)u^b(x),\qquad k_{ab}=k_{ba} .
 \label{eq:lapse-multiplication}
\end{equation}
The multipliers are fixed algebraically wherever $k_{ab}$ is nonsingular. Varying the local proper time $N\,dt$ weights distinct spatial regions independently and forces reciprocity pointwise. By contrast, $\nabla\cdot(N\nabla A)$ violates the factorization hypothesis even though $\nabla\cdot(N\nabla u)$ is formally self-adjoint at each fixed $N$.

\textit{Degrees of freedom in modified gravity.}---We apply both criteria first to covariant $f(\Q)$ gravity on a branch with $f''(\phi)\ne0$, $\varphi=f'(\phi)\ne0$, and $U(\varphi)=\varphi\phi-f(\phi)$. Keep the affine connection coordinates $\xi^a$ ($a=0,\dots,3$) as spacetime scalars with invertible $\partial_\mu\xi^a$, $E_i^a=\partial_i\xi^a$, independent normal velocities $v^a$, and dual frame $(\theta_a,e_a^i)$ obeying $\theta_a v^a=1$, $\theta_a E_i^a=0$, $e_a^i v^a=0$, and $e_a^i E_j^a=\delta^i_j$. With $D_t=\partial_t-N^i\partial_i$, $b=h^{ij}\theta_a\partial_i E_j^a$, $\beta=e_a^i\partial_i v^a+b$, and $s_a=e_a^i\partial_i\varphi$, integrating $\Q=\mathcal R+\Dc_\mu B^\mu$ by parts in $\sqrt{-g}[\varphi\Q-U(\varphi)]$ gives, up to boundary terms (Sec.~S4),
\begin{equation}
 \begin{aligned}
 \La_1={}&N\sqrt h\,\varphi(K_{ij}K^{ij}-K^2)+\sqrt h\,(s_a D_t v^a-\beta D_t\varphi)\\
 &+p_a(D_t\xi^a-Nv^a)-V_{\rm sp},
 \end{aligned}
 \label{eq:cov-parent}
\end{equation}
where $V_{\rm sp}=N\sqrt h\,[U(\varphi)-\varphi\,{}^{(3)}\mathcal R+U^i\partial_i\varphi+\Dc_i\Dc^i\varphi]$ contains no velocities ($U^i$ is defined in Appendix~\ref{app:cov}). Eliminating $(\pi_{\xi^a}-p_a,\pi_{p_a})$ leaves 19 canonical pairs with $p_a$ conjugate to $\xi^a$ and $P_a$ conjugate to $v^a$. For $\varphi\ne0$ the six metric velocities are invertible via $\pi^{ij}=\sqrt h\,\varphi(K^{ij}-Kh^{ij})$, leaving nine $p_a$-independent primaries: $\pi_N,\pi_i$, $\Co_a=P_a-\sqrt h\,s_a$, and $\Co_\varphi=\pi_\varphi+\sqrt h\,\beta$. Equations~\eqref{eq:restricted-bracket}--\eqref{eq:connection-antisymmetry} transfer primary cancellation from Eq.~\eqref{eq:ref-symbol} without fixing $\xi^a$ (see the primary brackets in Appendix~\ref{app:cov}).

Write $H_\perp[N]+D[\vec N]=\int d^3x\,(N\mathcal H_\perp+N^i\mathcal H_i)$ for the canonical Hamiltonian (Sec.~S4) and set $t_i=\partial_i\ln\sqrt h-e_a^k\partial_i E_k^a+\theta_a\partial_i v^a$. Where $\partial_i\varphi$ and $t_i$ are linearly independent, the five-dimensional $(\Co_a,\Co_\varphi)$ primary block has rank four (Appendix~\ref{app:cov}), leaving the single combination $\Co_z[\eta]=\int d^3x\,\eta z^a P_a$ with $\zeta^i=(\epsilon^{ijk}/\sqrt h)\partial_j\varphi\,t_k$ and $z^a=E_i^a\zeta^i$, where $\epsilon^{ijk}$ is the antisymmetric symbol with $\epsilon^{123}=1$. With $\delta_\eta=\{\cdot,\Co_z[\eta]\}$, we obtain $\delta_\eta v^a=\eta z^a$, $\delta_\eta p_a\approx\partial_i(\eta\sqrt h\,\zeta^i s_a)$, and $\delta_\eta U^i=-\eta b\zeta^i$ (Appendix~\ref{app:cov}). When $H_\perp[N]$ is varied, $\delta_\eta U^i\,\partial_i\varphi=-\eta b\zeta^i\partial_i\varphi=0$, and integrating the variation of $p_a v^a$ by parts yields the lapse-gradient term $-\eta\sqrt h\,\zeta^i s_a v^a\,\partial_i N=0$ because $s_a v^a=0$. Shifts generate spatial diffeomorphisms and leave the primary surface invariant, establishing the first line of
\begin{equation}
 \begin{aligned}
 \{\Co_z[\eta],H_\perp[N]\}&\approx_1-\int d^3x\,N\eta\Co_\zeta,\\
 \{\Co_\zeta(x),\Co_z[\eta]\}&\approx\eta(x)\Omega(x),
 \end{aligned}
 \label{eq:cov-factor}
\end{equation}
with $\Co_\zeta=\zeta^i(p_a E_i^a-\sqrt h\,s_a\partial_i v^a)$. Because $v^a$ is an independent variable, all nine primaries, $\Co_z$, and $\Co_\zeta$ are independent of $N$, and the four invertible primary equations remain solvable on the same $\Co_\zeta=0$ data for every positive $N$. Local lapse factorization~\eqref{eq:lapse-multiplication} therefore excludes all $\partial_i\eta$ from the second line, where $\Omega$ includes the variation of $z^a$ (Appendix~\ref{app:cov}).

Where $\Omega\ne0$, these six constraints are second class. Once they are eliminated via the Dirac bracket $\{\cdot,\cdot\}_*$ without imposing $\mathcal H_\perp$ and $\mathcal H_i$, $H_\perp[N]+D[\vec N]$ generates all non-lapse, non-shift Euler equations of the parent action for arbitrary $N$ and $N^i$ (Appendix~\ref{app:cov}). Applying the spacetime diffeomorphism Noether identity along $Mn^\mu$ gives
\begin{equation}
 \begin{aligned}
 \{H_\perp[M],H_\perp[N]+D[\vec N]\}_*
 &=-H_\perp[N^i\partial_i M]\\
 &\quad+D[h^{ij}(M\partial_j N-N\partial_j M)].
 \end{aligned}
 \label{eq:cov-normal}
\end{equation}
Setting $N^i=0$ isolates $\{H_\perp[M],H_\perp[N]\}_*$, which together with the $D$-invariance of the six second-class constraints ensures that the four geometric equations propagate without restricting the slicing. Since $\{\xi^a,H_\perp[M]+D[\vec w]\}_*=Mv^a+w^iE_i^a$ and $(v,E_i)$ is invertible, these four generators are independent and combine with $\pi_N,\pi_i$ into eight first-class constraints. Explicit regular data with $\Omega=4$ in Appendix~\ref{app:cov} then establish
\begin{equation}
 N_{\rm DoF}=\frac{2\times19-2\times8-6}{2}=8.
 \label{eq:cov-count}
\end{equation}

In the coincident gauge $\xi^a=x^a$ (11 pairs, five primaries), maintaining the gauge sets $v^0=1/N$ and $v^i=-N^i/N$, removing local lapse freedom. Where $\nabla\varphi$ and $\nabla F$ ($F=\sqrt h/N$) are linearly independent, the primary bracket matrix has rank four, fixing four multipliers and leaving one shift null direction $\chi^i$. Consistency along $\chi^i$ yields the secondary constraint $\Co_\chi=2\chi^i(h_{ij}\Dc_k\pi^{jk}+F\partial_i N^j\partial_j\varphi)\approx0$. Because $\partial_i N^j$ enters $\Co_\chi$ linearly, $\dot{\Co}_\chi\approx0$ contains at most first-order spatial derivatives of the single remaining multiplier; the corollary of Eq.~\eqref{eq:secondary-jacobi} removes them, and $k_\chi\ne0$ fixes that multiplier, leaving six second-class constraints and eight degrees of freedom (Sec.~S5).

Two further teleparallel theories isolate the secondary and primary criteria separately. First, Hamiltonian analyses of four-dimensional Weitzenb\"ock $f(T)$ gravity have reported both five \cite{LiMiaoMiao2011,BlagojevicNester2020} and three \cite{FerraroGuzman2018} degrees of freedom. Because $\sqrt{-g}(T-\Q_0)=\partial_\mu(C_I^{\mu\nu}\partial_\nu q^I)$ is first order on both sides, $C_I^{(\mu\nu)}=0$ transfers the metric tilt test to all six Lorentz directions. Setting $s_a=E_a{}^i\partial_i\varphi$ ($a=1,2,3$) and adopting the boost $L$, functional $c$, and Lorentz generator $Z$ defined in Appendix~\ref{app:ft}, the seven Lorentz--scalar primaries of the 17-pair Hamiltonian have rank six wherever $s_a s_a>0$ and $c(L)\ne0$. The remaining direction $Z$ satisfies $s_b Z_{ab}=0$, which removes lapse gradients; because all primaries and $\Co_Z$ are independent of $N$ while the rank-six block remains invertible as $N$ varies, Eq.~\eqref{eq:lapse-multiplication} yields $\{\Co_Z(x),\Co[uZ]\}\approx k_Z(x)u(x)$. Appendix~\ref{app:ft} exhibits regular data with $k_Z=2rs\ne0$, so on the branch $\varphi\ne0$, $s_a s_a>0$, $c(L)k_Z\ne0$, eight first-class and eight second-class constraints leave five degrees of freedom.

Second, parity-violating STEGR \cite{GanzSpinelli2026}, $\La=\sqrt{-g}[\tfrac12\Q+c_{\rm PV}\varepsilon^{\mu\nu\rho\sigma}Q_{\mu\nu\alpha}Q_{\rho\sigma\beta}g^{\alpha\beta}]$ in the coincident gauge, adds no $k_\mu k_\rho$ term to $W(k)$ by antisymmetry of $\varepsilon^{\mu\nu\rho\sigma}$. Dropping the ADM boundary term in the parity-even sector leaves shift primaries $\Co_r=\pi_r+A_{rm}{}^j\partial_j N^m$ with $A_{rm}{}^j=-A_{mr}{}^j$, canceling both test-function gradients in $\{\Co_r,G[u]\}=u^l\partial_j A_{lr}{}^j$. On a Cartesian patch with $h_{ij}=\delta_{ij}$, $N=1+az>0$, and $N^i=(0,bx,0)$, the primary matrix has $\det\M=a^2 b^2[F_{\rm PV}'(N)]^4\ne0$ for $F_{\rm PV}=2c_{\rm PV}/N^2$ and $abc_{\rm PV}\ne0$, so all four multipliers are fixed algebraically, leaving eight modes (Sec.~S3 compares the normalization and signs with Ref.~\cite{GanzSpinelli2026}).

Table~\ref{tab:counts} compares the three scalar-tensor representations $\La=\sqrt{-g}[\varphi\mathcal R-U(\varphi)-B^\mu\partial_\mu\varphi]$. In metric $f(\mathcal R)$ gravity \cite{Deruelle2009}, $-2N\sqrt h\,Kn^\mu\partial_\mu\varphi$ couples trace and scalar velocities (rank seven). In $f(T)$ and $f(\Q)$, $B^\mu$ cancels this mixing (rank six), and the distinct velocity-linear symplectic structures account for the difference between five and eight modes.

\begin{table}[!htbp]
\caption{Local Hamiltonian counts on regular vacuum branches of four-dimensional auxiliary-scalar formulations.}
\label{tab:counts}
\begin{ruledtabular}
\begin{tabular}{lccc}
 & $f(\mathcal R)$ & $f(T)$ & Covariant $f(\Q)$ \\
\hline
Canonical pairs & 11 & 17 & 19 \\
Velocity Hessian rank & 7 & 6 & 6 \\
Primary constraints & 4 & 11 & 9 \\
Primary bracket rank & 0 & 6 & 4 \\
First-class constraints & 8 & 8 & 8 \\
Second-class constraints & 0 & 8 & 6 \\
Degrees of freedom & 3 & 5 & 8 \\
\end{tabular}
\end{ruledtabular}
\end{table}

\textit{Recovery of a longitudinal mode.}---In Cartesian coincident coordinates ($b_{ij}=\gamma^k{}_{ij}=0$, $t_i=\partial_i\ln F$), substituting $\mathcal H_i=0$ and $P_a=\sqrt h\,s_a$ links the covariant and coincident secondary constraints by
\begin{equation}
 \Co_\zeta\approx\frac{N}{\sqrt h\,F^2}\Co_\chi,\qquad
 \chi^i=\frac{\sqrt h\,F^2}{N}\zeta^i .
 \label{eq:psi-chi}
\end{equation}
Direct evaluation of the final brackets gives
\begin{equation}
 \begin{aligned}
 \Omega&=2\sqrt h\,\zeta^i\zeta^j\partial_i\partial_j\varphi,\qquad
 k_\chi=-2F\chi^i\chi^j\partial_i\partial_j\varphi,\\
 \Omega&=-\frac{N^2}{\sqrt h\,F^5}k_\chi .
 \end{aligned}
 \label{eq:omega-kchi}
\end{equation}
Both pairings vanish on the same locus in their common domain. The axisymmetric odd-parity sector isolates the longitudinal mode governed by this final bracket, leaving the dynamics of modes tied to a drop in primary rank undetermined.

Consider a smooth axisymmetric $f(\Q)$ background invariant under angular reflection in Cartesian coincident coordinates ($x=r\cos\theta$, $z=r\sin\theta$, $r>0$, $X=\partial_\theta$), where $\chi=\lambda X$ wherever $\nabla\varphi$ and $\nabla F$ are independent. Perturbing the odd-parity sector by $ds^2=\gamma_{ab}dx^a dx^b+\rho^2(d\theta+A_a dx^a)^2$ with $x^a=(t,r,y)$, $\partial_\theta=0$, $\rho^2=h_{ij}X^iX^j$, and $\mathcal F_{ab}=\partial_a A_b-\partial_b A_a$ decouples $A_a$ from all even perturbations at quadratic order. Transforming the flat connection ($\hat\Gamma^r{}_{\theta\theta}=-r$, $\hat\Gamma^\theta{}_{r\theta}=1/r$) while keeping $F,\sqrt h$ in the Cartesian chart leaves the volume element $\sqrt{-g}=\rho\sqrt{-\gamma}$ independent of $A_a$ and shifts the Ricci scalar and nonmetricity boundary current at fixed even fields by (Sec.~S5)
\begin{equation}
 \Delta\mathcal R=-\tfrac14\rho^2\mathcal F_{ab}\mathcal F^{ab},\qquad
 \Delta B^a=-r\delta^a_r A_b A^b ,
 \label{eq:ax-shifts}
\end{equation}
where $\Delta B^a$ arises from $\hat\Gamma^r{}_{\theta\theta}g^{\theta\theta}$ with $g^{\theta\theta}=\rho^{-2}+A_b A^b$. Since $\Delta\Q$ starts at second order, only $f'(\bar{\Q})\Delta\Q$ contributes at this order. Integrating $\sqrt{-g}\,\varphi\Dc_\mu\Delta B^\mu$ by parts gives $-\sqrt{-g}\,\Delta B^a\partial_a\varphi=\rho\sqrt{-\gamma}\,r(\partial_r\varphi)A_b A^b$. The action per unit angle is
\begin{equation}
 \begin{aligned}
 S_{\rm ax}^{(2)}&=\int d^3x\sqrt{-\gamma}\,C
 \left(-\tfrac14\mathcal F_{ab}\mathcal F^{ab}-\tfrac12 m^2 A_a A^a\right),\\
 C&=\rho^3\varphi .
 \end{aligned}
 \label{eq:ax-action}
\end{equation}
Because $X\varphi=0$ and $X^j\partial_j X=-r\partial_r$ imply $X^i X^j\partial_i\partial_j\varphi=r\partial_r\varphi$, Eq.~\eqref{eq:omega-kchi} relates the effective mass directly to the unit-normalized final pairing,
\begin{equation}
 m^2=-\frac{\Omega}{\sqrt h\,\varphi|\zeta|_h^2}
 =\frac{k_\chi}{F\varphi|\chi|_h^2}
 =-\frac{2r\partial_r\varphi}{\rho^2\varphi}.
 \label{eq:ax-mass}
\end{equation}
Evaluated from the nondegenerate side, the final expression has a regular homogeneous limit where null-vector normalization fails and $A_a\mapsto A_a+\partial_a\sigma$ symmetry returns.

Consider a smooth family of such axisymmetric backgrounds approaching a spatially flat FLRW geometry, with $\varphi=\varphi_0(t)+\delta\psi+O(\delta^2)$ and $F=F_0(t)+\delta F_1+O(\delta^2)$ through first derivatives, where $\partial_r\psi\ne0$, $\nabla\psi$ and $\nabla F_1$ are linearly independent, $\varphi_0\ne0$, and $\rho_0,N_0>0$. In the Cartesian chart, $\chi^i=(F/N)\epsilon^{ijk}\partial_j\varphi\,\partial_k F$ gives
\begin{equation}
 \lambda=\frac{F}{Nr}
 (\partial_r\varphi\,\partial_y F-\partial_y\varphi\,\partial_r F),
 \qquad |\chi|_h^2=\rho^2\lambda^2 .
 \label{eq:ax-length}
\end{equation}
Hence $\lambda=O(\delta^2)$ and $|\chi|_h^2=O(\delta^4)$, while Eq.~\eqref{eq:ax-mass} yields $k_\chi=-2F\lambda^2 r\partial_r\varphi=O(\delta^5)$; dividing by the squared length removes four powers of $\delta$.

In a local orthonormal frame with frozen coefficients, take $A_\parallel=\sqrt{2}\,u\cos(ks)$ and $A_0=\sqrt{2}\,a_0\sin(ks)$ with $s$ along the wave vector. Averaging over one wavelength gives the density $C[(\dot u-ka_0)^2+m^2 a_0^2-m^2 u^2]/2$; for fixed $k>0$ and $k^2+m^2\ne0$, eliminating $a_0$ via $(k^2+m^2)a_0=k\dot u$ yields the longitudinal kinetic coefficient of $\dot u^2/2$:
\begin{equation}
 Z_\parallel(k)=\frac{Cm^2}{k^2+m^2}
 =-\delta\,\frac{2\rho_0 r}{k^2}\partial_r\psi+O(\delta^2).
 \label{eq:ax-linear}
\end{equation}
For $k^2\gg |m^2|$, $Z_\parallel$ has the opposite sign to $\partial_r\varphi$, whereas the transverse kinetic coefficient $C=\rho^3\varphi$ has the sign of $\varphi$. In this regime both polarizations have positive kinetic energy precisely when $\varphi>0$ and $\partial_r\varphi<0$, which also gives $m^2>0$. Appendix~\ref{app:ax} establishes the same scaling for spatially varying coefficients and fixed nonzero longitudinal profiles supported where $\partial_r\psi$ has a strict sign.

Section~S5 gives explicit constraint data on a flat slice with $K_{ij}=0$, $\varphi=\varphi_c+\delta r^2/2>0$, and $F=1+\delta y$, for which $\Omega=2\delta^5 r^2/F^2$ and $m^2=-2\delta/\varphi$ in local units. Evaluated on this slice at fixed $k>0$ and small $|\delta|$, $Z_\parallel(k)$ is negative (ghostlike) for $\delta>0$ and positive for $\delta<0$, realizing $k_\chi=O(\delta^5)$ and $Z_\parallel=O(\delta)$ simultaneously. These scalings are established on a single initial slice, and whether the construction extends to an evolving axisymmetric family approaching expanding FLRW remains open.

\textit{Conclusion.}---Two geometric probes of the initial hypersurface govern multiplier locality: tilting the normal tests whether the momentum map preserves its null directions to first order, while varying the local lapse tests secondary reciprocity. Whenever multiplier derivatives instead survive, the consistency operator must be solved on the domain fixed by spatial boundary conditions; at the primary stage, a solution exists if and only if $-\{\Co_A,H_c\}\in\operatorname{Ran}\M$, with ambiguity spanning $\ker\M$ (Sec.~S6). In covariant $f(\Q)$ gravity, the antisymmetric connection current and local lapse factorization close the constraint chain on an eight-mode regular branch. Near homogeneity in the axisymmetric sector, four of the five powers of $\delta$ in $k_\chi$ originate from the normalization of $\chi$, so the unit-normalized pairing directly sets the linear recovery of the longitudinal kinetic term at fixed $k>0$.

\begin{acknowledgments}
This work was supported by the National Natural Science Foundation of China (Grants No.~U25D9001 and No.~12575053) and the Open Fund of the Key Laboratory of Quark and Lepton Physics (MOE), Central China Normal University (Grant No.~QLPL2025P01).
\end{acknowledgments}

\bibliography{refs}

\onecolumngrid
\vspace{0.6em}
\begin{center}
\textbf{End Matter}
\end{center}
\vspace{-0.4em}
\twocolumngrid
\appendix
\setcounter{secnumdepth}{1}

\section{Covariant \texorpdfstring{$f(\Q)$}{f(Q)} closure, data, and coincident map}
\label{app:cov}

In Eq.~\eqref{eq:cov-parent}, $\gamma^k{}_{ij}=e_a^k\partial_i E_j^a$, $a_i=\theta_a\partial_i v^a$, $U^i=h^{jk}e_a^i\Dc_j E_k^a-h^{ij}(e_a^k\Dc_j E_k^a+a_j)$. In the split, $B^\mu-B_0^\mu=C_a^{\mu\nu\beta}\partial_\nu E_\beta^a$ has $C_a^{0i0}=e_a^i/N^2$ and $C_a^{0ij}=\theta_a h^{ij}/N-e_a^i N^j/N^2$, leaving $L=N\sqrt h\,\varphi(K_{ij}K^{ij}-K^2)+\sqrt h\,e_a^i(\partial_i\varphi\,\dot v^a-\partial_i v^a\,\dot\varphi)-\sqrt h\,b\dot\varphi$. Varying the gradients by $k_\mu(H_{ij},\nu,w^i,r^a,\sigma)$ cancels the mixed $(v^a,\varphi)$ term identically, $2\sqrt h\,e_a^i[(k_i\sigma)(k_0 r^a)-(k_i r^a)(k_0\sigma)]=0$, leaving $\delta^2 L=\frac{\sqrt h\,\varphi}{2N}[D_{ij}D^{ij}-(h^{ij}D_{ij})^2]$ with $D_{ij}=(k_0-N^\ell k_\ell)H_{ij}-k_i w_j-k_j w_i$. Setting $D_{ij}=0$ gives $H_{ij}=\epsilon(s_i w_j+s_j w_i)/(1-\epsilon N^\ell s_\ell)$ with $(\nu,w^i,r^a,\sigma)$ free, extending all nine null directions explicitly.

Evaluating the primary brackets on $\Sigma_1$ gives $\M_{ab}=\sqrt h\,(\theta_a s_b-\theta_b s_a)$ and $\M_{a\varphi}=\sqrt h\,[e_a^i t_i+\theta_a(2b-\beta)]$, whose minor on $(v,E_i,E_j,\varphi)$ is $h^2(\partial_i\varphi\,t_j-\partial_j\varphi\,t_i)^2$. Using the variations preceding Eq.~\eqref{eq:cov-factor}, we find $\delta_\eta t_i=2\eta b_{ij}\zeta^j$ ($b_{ij}=\theta_a\partial_i E_j^a$), $\delta_\eta s_a=0$, and $\delta_\eta U^i=-\eta b\zeta^i$. Varying both factors of $\Co_\zeta=\zeta^i J_i$ ($J_i=p_a E_i^a-\sqrt h\,s_a\partial_i v^a$) yields
\begin{equation}
 \Omega=\frac{2}{\sqrt h}\epsilon^{ijk}\partial_j\varphi\,b_{k\ell}\zeta^\ell J_i
 +2\sqrt h\,\zeta^i\zeta^j(\partial_i\partial_j\varphi-\gamma^k{}_{ij}\partial_k\varphi).
 \label{eq:app-omega}
\end{equation}

Varying $p_a$ enforces $D_t\xi^a=Nv^a$, while the $v^a$ equation fixes $p_a=\mathcal E_a^{(v)}/N$, where $\mathcal E_a^{(v)}$ denotes the Euler derivative with respect to $v^a$ of the $p_a$-independent terms in $\La_1$. Substituting these back recovers the exact chain-rule Euler variations of the original covariant action, including the lapse and shift derivatives $-\mathcal H_\perp$ and $-\mathcal H_i$.

Let $\{\cdot,\cdot\}_{(4)}$ eliminate the four primary constraints in the invertible block. In the order $(\Co_z,\Co_\zeta)$ the remaining bracket operator is weakly
\begin{equation}
 \begin{pmatrix}
 0 & -\Omega\\
 \Omega & \{\Co_\zeta,\Co_\zeta[\,\cdot\,]\}_{(4)}
 \end{pmatrix}.
\end{equation}
For $\Omega\ne0$, the first row fixes the smearing of $\Co_\zeta$ and the second then fixes that of $\Co_z$, even if the lower right entry differentiates its argument. On the six-constraint reduction, Eq.~\eqref{eq:cov-factor} forces the $\Co_\zeta$ multiplier to vanish for arbitrary lapse and shift; since only $\Co_\zeta$ contains $p_a$, the variation $\delta\xi^a=Mv^a+w^iE_i^a$ is unaffected by projection, and all non-lapse, non-shift Euler equations hold. Substituting $\delta N=\dot M-N^i\partial_i M$ and $\delta N^i=h^{ij}(M\partial_j N-N\partial_j M)$ (the Lie derivative along $Mn^\mu$) into the local Noether identity $\int dt\,d^3x\,(\mathcal H_\perp\delta N+\mathcal H_i\delta N^i)=0$ and integrating $\dot M$ by parts yields Eq.~\eqref{eq:cov-normal}.

On a Cartesian patch, take $h_{ij}=\delta_{ij}$, $\pi^{ij}=0$, $\xi^a=(0,x,y,z)$, $v^a=(e^y,0,0,0)$, $\varphi=\varphi_c+x+z^2$ ($f''(\phi)\ne0,\varphi_c\ne0$), and $p_a=(-e^{-y}[U(\varphi)+2],0,0,0)$, and set the remaining momenta by the primaries. Then $b_{ij}=\gamma^k{}_{ij}=\beta=J_i=0$, $\mathcal H_\perp=\mathcal H_i=0$, $t_i=\partial_i y$, $\zeta^i=(-2z,0,1)^i$, and $\Omega=4$. In coincident coordinates, $N=e^{-y}$ and $N^i=0$ give $F=e^y$ and $k_\chi=-4e^{7y}$, as in Eq.~\eqref{eq:omega-kchi}. This example establishes that the regular branch is nonempty.

\section{Secondary closure and regular data in \texorpdfstring{$f(T)$}{f(T)} gravity}
\label{app:ft}

We raise and lower spatial frame indices with $\delta_{ab}$ and sum over repeated spatial frame indices regardless of position. Write $e^A{}_\mu=\Lambda^A{}_B\bar e^B{}_\mu$ with $\bar e^0=N\,dt$, $\bar e^a=E^a{}_i(dx^i+N^i dt)$, $E^a{}_i E^a{}_j=h_{ij}$, $\Omega_\mu=\Lambda^{-1}\partial_\mu\Lambda$, $s_a=E_a{}^i\partial_i\varphi$, and $b=E_a{}^i(\Omega_i)_{0a}$. The seven Lorentz--scalar primaries are $\Co[\xi]=\pi[\xi]+2\int d^3x\,\sqrt h\,s_a\xi_{0a}$ and $\Co_\varphi[v]=\int d^3x\,v(\pi_\varphi-2\sqrt h\,b)$, with brackets $\{\Co[\xi],\Co[\eta]\}\approx2\int d^3x\,\sqrt h\,s_a[\xi,\eta]_{0a}$ and $\{\Co[\xi],\Co_\varphi[v]\}=2\int d^3x\,\sqrt h\,v\,c(\xi)$, where $c(\xi)=E_a{}^i[\Omega_i,\xi]_{0a}-\partial_i(\sqrt h\,E_a{}^i)\xi_{0a}/\sqrt h$. For $s_a=(0,0,s)$ ($s>0$), the boost $L_{03}=1$ commutes with $J=R_{12}$, where $(R_{ab})_{cd}=\delta_{ac}\delta_{bd}-\delta_{ad}\delta_{bc}$ for spatial indices. The remaining null direction is $Z=J-[c(J)/c(L)]L$ when $c(L)\ne0$.

With $\delta_{uZ}=\{\cdot,\Co[uZ]\}$, the primary surface gives $\delta_{uZ}\pi^{ij}\approx u\,\delta_Z\pi^{ij}$, where $\delta_Z\pi^{ij}=-2Z_{0a}\partial(\sqrt h\,s_a)/\partial h_{ij}$. Because $s_b Z_{ab}=0$ eliminates $\partial_i N$ in $\delta_{uZ}H_c\approx\int d^3x\,Nu\Co_Z$ with
\begin{equation}
 \Co_Z=2K_{ij}\delta_Z\pi^{ij}+2\partial_i(\sqrt h\,E_a{}^i s_b)Z_{ab}-2\sqrt h\,E_a{}^i s_b[\Omega_i,Z]_{ab},
\end{equation}
local lapse factorization~\eqref{eq:lapse-multiplication} removes all $\partial_i u$ in $\{\Co_Z(x),\Co[uZ]\}\approx k_Z(x)u(x)$. Taking Cartesian $h_{ij}=\delta_{ij}$, $E^a{}_i=\delta^a_i$, $\pi^{ij}=0$, $\Lambda=\exp(rx R_{13})$, and $\varphi=\varphi(z)$ with $s=d\varphi/dz=U(\varphi)/(2r)>0$ ($r,U$ of equal sign) gives $\Co_\perp=\Co_i=\Co_Z=0$ (Sec.~S4), $Z=J$, and primary minor $(2s)^4(2r)^2$. Along the rotation generated by $J$, the spatial connection stays purely rotational while the metric momentum remains zero, so $c(J)=0$ persists, $\delta_J Z=0$, and $[[R_{13},J],J]=-R_{13}$ gives $k_Z=-2rs[[R_{13},J],J]_{13}=2rs\ne0$. At fixed $\varphi,h_{ij}$, varying $r$ shifts $\Co_\perp$ by $-2s\,\delta r$ while keeping $\Co_Z=0$, whereas varying $\partial_j\pi^{ij}$ independently shifts $\Co_i$ while $\Co_\perp$ is stationary in $\pi^{ij}$ and $\delta_J\pi^{ij}=0$, proving independence of $\Co_\perp,\Co_i$. 

Invariance under spacetime Lie derivatives yields $\partial_\mu(\mathcal E_A{}^\mu e^A{}_\nu)=\mathcal E_A{}^\mu\partial_\nu e^A{}_\mu+\mathcal E_\varphi\partial_\nu\varphi$. At fixed lapse and shift, variations of $h_{ij}$ and $\Lambda$ span the spatial tetrad variations, so their Euler equations express $\mathcal E_A{}^i$ as linear combinations of $\mathcal E_A{}^0$. After eliminating the eight second-class constraints via the Dirac bracket, $\delta_{uZ}H_c\approx_1\int d^3x\,Nu\Co_Z\approx_2 0$ with $k_Z\ne0$ sets the multiplier of $\Co_Z$ to zero for arbitrary $N$ and $N^i$, so $H_c=\int d^3x\,(N\Co_\perp+N^i\Co_i)$ reproduces all non-lapse, non-shift Euler equations (including $\mathcal E_\varphi=0$). The Lie-derivative identity therefore yields homogeneous propagation of $\mathcal E_A{}^0$ (equivalently $\Co_\perp=\Co_i=0$ for an invertible tetrad) for arbitrary $N,N^i$. Since the reduced total Hamiltonian is a linear combination of $\Co_\perp,\Co_i,\pi_N,\pi_i$, their homogeneous propagation implies their smeared Dirac brackets vanish weakly, leaving eight first-class constraints.

\section{Longitudinal scaling without freezing coefficients}
\label{app:ax}

On a fixed bounded patch away from the axis, let $s_{IJ}$ ($I,J=r,y$) be the spatial metric of $\gamma_{ab}$, $s=\det s_{IJ}$, $P=\sqrt s\,C/N$, and $W=Pm^2$. For smooth compactly supported $\sigma$, take $A_I=0$, $\dot A_I=\dot u\,\partial_I\sigma$, $A_t=\dot u\,\sigma+a$, and $a=0$ on the boundary. Since $\mathcal F_{IJ}=A_I=0$, the shift drops out of the kinetic functional
$\tfrac12\int dr\,dy\,[Ps^{IJ}\partial_I a\partial_J a+W(\dot u\,\sigma+a)^2]$,
yielding the elliptic equation $[-\partial_I(Ps^{IJ}\partial_J)+W]a=-W\dot u\,\sigma$. For uniformly regular $s_{IJ}$ and $|P|$ bounded away from zero, the Dirichlet gradient operator has a uniform spectral gap away from zero while $W=O(\delta)$ uniformly along the family approaching FLRW. Hence the inverse is uniformly bounded, $a=O(\delta\dot u)$, and substitution gives the reduced quadratic coefficient
\begin{equation}
 Z_\sigma=-2\delta\int dr\,dy\,\frac{\sqrt{s_0}\,\rho_0 r}{N_0}(\partial_r\psi)\sigma^2+O(\delta^2).
\end{equation}
Whenever $\sigma\ne0$ is supported where $\partial_r\psi$ has strict sign, the $O(\delta)$ term is nonzero, establishing the leading $O(\delta)$ scaling for fixed longitudinal profiles with spatially varying coefficients.

\end{document}